\documentclass[letterpaper]{article}
\usepackage[preprint]{aaai2027}
\usepackage[hyphens]{url}
\usepackage{graphicx}
\usepackage{natbib}
\usepackage{caption}
\usepackage{amsmath,amssymb}
\title{LeanRAN: Toward Energy-Efficient Convergence of Wireless and AI Services on Shared 6G Infrastructure}

\author{
    Rafid Umayer Murshed,
    Elahe Soltanaghai
}
\affiliations{
    Department of Computer Science, University of Illinois Urbana-Champaign\\
    \texttt{\{rum3, elahe\}@illinois.edu}
}

\begin{document}
\maketitle

\begin{abstract}
AI radio access networks (AI-RAN) envision transforming wireless base
stations into shared computing platforms for wireless and AI services
at the edge. However, the growing computational and memory demands of
6G radio processing threaten the energy-efficiency benefits of this
convergence. We identify a fundamental source of this inefficiency in
the mismatch between wireless physics and radio software. While wireless
signals propagate along a limited number of physical paths, existing
base stations store and process dense channel state information (CSI)
across every antenna and frequency. We introduce LeanRAN, a GPU-based
system that performs conventional radio processing tasks
directly on physical path representations without reconstructing dense
CSI. LeanRAN reduces the computational and memory scaling costs of radio
processing while preserving the outputs of dense CSI processing under
the same channel model. Across three GPUs with 256 antennas, LeanRAN
roughly halves processing time, reduces GPU energy consumption by
41--53\%, and supports at least twice as many cells within the same
deadline. On shared GPU infrastructure, these savings improve concurrent
language model throughput by up to 45\% at the same radio update rate.
\end{abstract}

\section{Introduction}
The emerging vision of AI-RAN seeks to transform wireless base stations from dedicated network infrastructure into shared computing platforms that support both wireless network operations and AI services at the edge. Major industry players, including NVIDIA, SoftBank, and Nokia, are actively pursuing this convergence to improve infrastructure utilization, reduce operational costs, and enable widespread deployment of low-latency AI services. However, realizing the energy-efficiency benefits of this convergence requires both wireless and AI workloads to operate efficiently within shared computational, memory, and power budgets. As wireless networks evolve toward 6G, increasing antenna counts, wider bandwidths, and higher-dimensional wireless channels are placing growing demands not only on GPU computation but also on memory capacity, bandwidth, and data movement. Left unaddressed, these demands could substantially limit the capacity available for AI services and undermine the very benefits motivating infrastructure sharing. This raises a fundamental question: \emph{\textbf{How can we reduce the computational, memory, and energy footprint of wireless processing to enable energy-efficient convergence of wireless and AI services on shared 6G infrastructure?}}

\begin{figure}[t]
\centering
\includegraphics[width=\columnwidth]{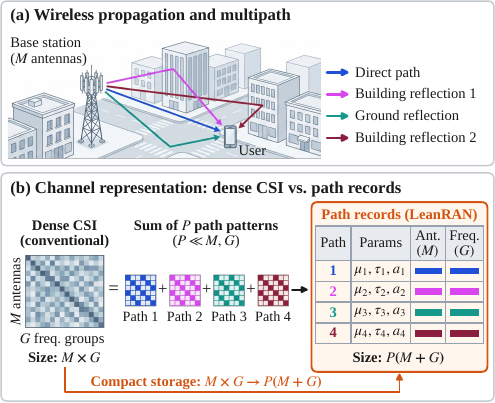}
\caption{(a) A signal reaches the user along a few paths. (b) Dense CSI is the sum of the path patterns. For each path, LeanRAN stores only its direction $\mu$, delay $\tau$, gain $a$, and its antenna and frequency patterns.}
\label{fig:concept}
\end{figure}

A major source of this growing resource demand is how wireless systems represent and process wireless channels. To determine which users can be served simultaneously and how signals should be directed toward them, a base station continuously maintains channel state information (CSI), which captures how wireless signals propagate between each user and each base station antenna across different frequencies. Conventional radio processing represents this information as a dense multidimensional array, whose size grows with the number of users, antennas, and frequency subcarriers. Doubling both the antenna array size and bandwidth, for instance, quadruples the amount of channel information that must be stored and processed within stringent real-time deadlines. Consequently, the very advances that increase wireless capacity can substantially increase the resource footprint of radio processing, leaving fewer resources available for AI services on shared infrastructure.

Existing approaches address different aspects of this resource scaling
challenge. Software base stations on CPUs \citep{ding2020agora,gong2023hydra}
and GPUs \citep{aerial,aerial26} optimize the execution of radio processing
to meet real-time deadlines. CSI compression techniques, ranging from 5G
codebooks \citep{ts38214} to neural encoders and path-based feedback
\citep{wen2018csinet,murshed2027gcno}, exploit compact channel representations
primarily to reduce communication overhead, typically reconstructing dense
CSI for downstream processing. More recently, GPU-sharing systems for
AI-RAN \citep{yao2026beaver,hamard2026scaleran,xue2026weaver} optimize
resource allocation across wireless and AI workloads. Despite their
complementary advances, these approaches largely retain dense CSI as the
underlying representation for radio processing. Rather than optimizing
how this representation is communicated, processed, or allocated
computational resources, we challenge the necessity of the dense
representation itself and ask a more fundamental question:
\emph{\textbf{Can radio processing operate directly on compact representations
of wireless channels while preserving the results of dense CSI processing?}}

The physics of wireless propagation offers a unique opportunity to address
this challenge. A wireless signal typically reaches a user along a limited
number of physical propagation paths, directly or through reflections from
surrounding objects (Figure~\ref{fig:concept}(a)). Each path is characterized
by its direction, propagation delay, and complex gain. These parameters give
rise to structured patterns across the antenna and frequency dimensions of
the wireless channel (Figure~\ref{fig:concept}(b)). Consequently, a
high-dimensional channel can be represented compactly through its underlying
physical propagation paths. For a fixed number of paths, doubling both the
antenna array size and bandwidth only doubles the storage requirements of
this factorized representation, whereas the dense representation quadruples.
However, the existence of a compact representation does not guarantee that
radio processing can be performed efficiently within that representation.
The fundamental challenge is to reformulate radio processing operations to
directly exploit this physical structure without reconstructing the dense
channel.

We address this challenge with \emph{LeanRAN}, a GPU-based radio processing system that updates wireless channels, selects users, and computes beamforming weights directly from their underlying physical propagation paths. At its core, we derive a closed-form formulation for computing the overlap between two users' channels, which determines whether they can be served simultaneously, directly from the directions, delays, and gains of their propagation paths. This transforms a high-dimensional computation across antennas and frequencies into a computation over a small number of path pairs, whose complexity remains constant for a fixed number of paths as antenna arrays and bandwidth grow. We further demonstrate how beamforming weights can be computed directly from the same representation without reconstructing dense CSI. By reducing the intrinsic computational and memory demands of radio processing, LeanRAN frees GPU resources for co-located AI workloads while reducing the energy footprint of wireless services. Our evaluation demonstrates that, with 256 antennas, a single GPU can support at least twice as many cells within the same real-time deadline while consuming 41--53\% less energy, and that a co-located language model can execute up to 45\% faster.

\section{LeanRAN Design}
\label{sec:design}

LeanRAN starts with a compact description of each user's wireless channel in terms of its propagation paths. However, reconstructing dense CSI from these paths for conventional radio processing would negate much of the computational advantage of this representation. This is particularly wasteful because a base station considers many users in each scheduling interval, or slot, but ultimately serves only a subset of them. LeanRAN therefore operates directly on the path parameters throughout radio processing. We first describe how LeanRAN maintains these parameters using path records (Section~\ref{sec:record}). We then explain how it uses these records to select users (Section~\ref{sec:gram}) and compute their beamforming weights (Section~\ref{sec:weights}) without reconstructing dense CSI.

\subsection{Path Records}
\label{sec:record}

A user's record stores each path's direction, travel time (delay), and complex gain (strength and phase). Each user measures its channel, extracts the few dominant paths, and sends them to the base station. GCNO \citep{murshed2027gcno} shows that such path-based feedback describes the channel more accurately than neural compression methods at the same feedback size. LeanRAN builds on this idea. The same paths that make feedback compact also make radio processing efficient, because the base station uses them directly, without extracting them or reconstructing dense CSI.

From these parameters, LeanRAN derives the two patterns in Figure~\ref{fig:concept}. For a plane wave arriving at equally spaced antennas along a line, its direction sets the phase change between successive antennas. Its delay similarly sets the phase change between equally spaced frequencies. We assume the antenna pattern is the same across the band.

We average the responses of adjacent pairs of frequency blocks (resource blocks) that share antenna weights, keeping any unpaired block as a separate group. For user $u$, summing the contributions of all $P_u$ paths gives the channel at frequency group $g$ and antenna $m$,
\begin{equation}
H_u[g,m]=\sum_{p=1}^{P_u} a_{u,p}\, D_{u}[p,g]\, S_{u}[p,m],
\label{eq:channel}
\end{equation}
where each path's gain $a_{u,p}$ scales the product of its frequency pattern $D_u[p,g]$ and antenna pattern $S_u[p,m]$.

A dense table stores all $MG$ combinations of $M$ antennas and $G$ groups. Alongside the path parameters, LeanRAN stores just $P_u(M+G)$ pattern values. Adding one antenna thus requires one new value per path, whereas the table needs one per frequency group.

This separation also simplifies updates. A small movement can change a signal's phase appreciably while barely changing its direction or delay. LeanRAN then updates only the gains. When a direction or delay changes, it recomputes the corresponding pattern (Section~\ref{sec:scaling}).

\subsection{User Selection from Paths}
\label{sec:gram}

LeanRAN compares the updated records to find users whose channels overlap little, making their signals easier to separate \citep{yoo2006optimality}.

We measure overlap with an inner product across the band. Substituting Eq.~\eqref{eq:channel} lets us compute the same score for users $u$ and $s$ by comparing pairs of paths,
\begin{equation}
\sum_{g,m} H_u[g,m]H_s[g,m]^{*}=\sum_{p=1}^{P_u}\sum_{q=1}^{P_s} a_{u,p}\,a_{s,q}^{*}\,\mathcal{A}_{pq}\,\mathcal{F}_{pq},
\label{eq:gram}
\end{equation}
where $\mathcal{A}_{pq}$ measures the overlap of the two antenna patterns and $\mathcal{F}_{pq}$ the overlap of the frequency patterns. The star denotes complex conjugation.

A fixed phase change at each step makes the products in each overlap a geometric series. Its closed form gives the exact sum without visiting every antenna or frequency group. For antennas spaced half a wavelength apart and indexed about the array center, the antenna overlap is
\begin{equation}
\mathcal{A}_{pq}=\frac{\sin\left(\tfrac{\pi}{2}M\Delta_{pq}\right)}{\sin\left(\tfrac{\pi}{2}\Delta_{pq}\right)},
\label{eq:dirichlet}
\end{equation}
where $\Delta_{pq}$ is the difference between the paths' direction cosines. For identical directions, the overlap is $M$. Equally spaced pairs of frequency blocks allow a similar calculation, with any unpaired block added separately.

Work per comparison changes from $O(MG)$ to $O(P_uP_s)$. With eight paths per user, LeanRAN compares 64 path pairs regardless of the array size or bandwidth. Both methods select users one at a time. Each step removes the channel components shared with selected users, then chooses the candidate with the highest remaining energy weighted by scheduling priority.

\subsection{Beamforming Weights from Paths}
\label{sec:weights}

\begin{figure}[t]
\centering
\includegraphics[width=\columnwidth]{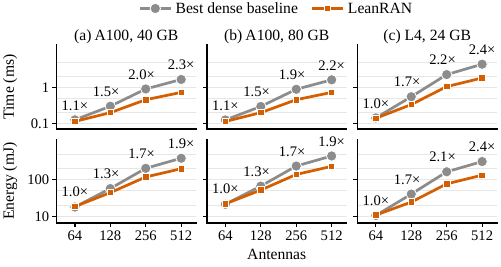}
\caption{Median time and GPU energy per slot for four cells, on logarithmic axes. Bandwidths are 100, 200, 400, and 400\,MHz from left to right. Labels divide the fastest dense baseline's time or energy by LeanRAN's.}
\label{fig:main}
\end{figure}

\begin{figure}[t]
\centering
\includegraphics{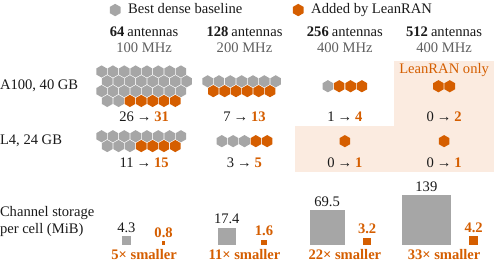}
\caption{Cells served within 0.5\,ms, and storage as square area. The 80\,GB A100 differs only at 256 antennas (2\,$\rightarrow$\,4).}
\label{fig:cells}
\end{figure}

Even users with little overlap across the band can interfere at individual frequencies. For the selected users, LeanRAN therefore computes separate antenna weights for each frequency group.

LeanRAN uses regularized zero-forcing \citep{peel2005vector}, which balances interference suppression against the transmit power it requires. For the selected users, Eq.~\eqref{eq:channel} gives $\mathbf{H}_g=\mathbf{B}_g\mathbf{S}$. Each row of $\mathbf{S}$ holds one path's antenna pattern. Each row of $\mathbf{B}_g$ weights one user's paths by their gains and frequency responses, with zeros for other users' paths. Substitution into the standard formula gives the weights
\begin{equation}
\mathbf{W}_g=\beta_g\,\mathbf{S}^{\mathsf H}\mathbf{B}_g^{\mathsf H}\big(\mathbf{B}_g\,\mathbf{S}\mathbf{S}^{\mathsf H}\,\mathbf{B}_g^{\mathsf H}+\alpha\mathbf{I}\big)^{-1},
\label{eq:direct}
\end{equation}
where $\alpha$ controls this balance and $\beta_g$ sets the transmit power.

Here $\mathbf{S}\mathbf{S}^{\mathsf H}$ contains the antenna overlaps from Eq.~\eqref{eq:dirichlet}. LeanRAN computes them once and reuses them across all frequency groups. Producing the final weights still requires work at every antenna. LeanRAN generates the channel values in small blocks and uses each block immediately, avoiding a full intermediate table in GPU memory. For the same modeled channels and selected users, this yields the same weights as regularized zero-forcing on dense CSI. Any error in the reported paths would therefore affect both equally.

\section{Evaluation}
\label{sec:eval}

Our evaluation asks three questions. How do processing time and energy use change as antenna arrays and bandwidth grow? Can one GPU serve more cells within the same deadline? If a language model shares the GPU, can it generate more tokens per second while the radio stays on schedule?

\subsection{Experimental Setup}

We evaluate two A100 GPUs (40 and 80\,GB) and a lower-power L4 (24\,GB, 72\,W). We vary array size and bandwidth over the range in Figure~\ref{fig:main} \citep{holma2023extreme,lee2026xmimo}. Across configurations we use the same urban street geometry, tracing up to eight paths per user with Sionna RT \citep{hoydis2023sionnart}.

In each slot, we reverse the channel phase for one eighth of each cell's 64 users, select 16 of 32 candidates, and compute beamforming weights. We measure time and GPU energy for these three steps with inputs already on the GPU. Energy comes from the GPU's built-in counter, averaged over about three seconds of consecutive slots. Channel estimation, data transfer, and applying the weights to data are not included.

We compare against dense CSI stored per resource block in half or single precision, or summed per frequency group in single precision (\emph{grouped dense CSI}). We test six implementations per method on each GPU using Triton \citep{tillet2019triton} and PyTorch and report the fastest dense baseline for each radio configuration. LeanRAN selects the same users as the reference across all 64 candidate pools. Before and after timing, all methods match double-precision weights for their selected users within $10^{-3}$ relative error.

\begin{figure}[t]
\centering
\includegraphics[width=\columnwidth]{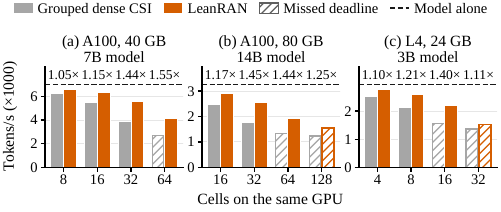}
\caption{Labels show LeanRAN's throughput divided by that of grouped dense CSI. Dashed lines show inference alone. Hatched bars indicate missed radio deadlines.}
\label{fig:ai}
\end{figure}

\subsection{Time and Energy of a Slot}
\label{sec:scaling}

LeanRAN's advantage grows with the size of the channel table. With 64 antennas, both approaches take similar time and LeanRAN uses slightly more energy (Figure~\ref{fig:main}). As the table grows, dense comparisons must read more values for every candidate, while LeanRAN still compares the same number of paths. At 256 antennas and 400\,MHz, storing channels for 64 users takes 69.50\,MiB per cell with grouped dense CSI and 3.18\,MiB with LeanRAN, a $22\times$ reduction (Figure~\ref{fig:cells}). For four cells on the 40\,GB A100, hardware counters show that grouped dense CSI reads nearly 50 times as much data per slot from GPU memory. Across all three GPUs at this array size, LeanRAN roughly halves processing time and reduces GPU energy per slot by 41--53\%. Both gains widen when we double the array without increasing bandwidth.

Much of the saving comes from deciding when to process individual frequency groups. The grouped baseline compares candidates in every group and reuses these comparisons for beamforming. LeanRAN compares candidates once across the band and defers the finer comparisons until it knows whom to serve. Generating weights then takes longer, but only selected users incur that cost. In the same 256-antenna example, the time saved in user selection is nearly three times the extra time spent generating weights.

Rebuilding both patterns for every updated user changes median time by less than 2\% on each GPU.

\subsection{Cells Served by One GPU}
\label{sec:cells}

Median time alone cannot tell us how often the GPU meets a deadline. Figure~\ref{fig:cells} reports the largest tested number of cells for which the GPU finishes within 0.5\,ms in at least 99\% of slots in each of three measurement windows. Allowing these steps the entire slot gives an upper bound on capacity in a complete radio stack.

At 256 antennas, LeanRAN supports four cells on both A100s. With two cells, dense processing finishes just before the deadline on the 80\,GB model and just after it on the 40\,GB model. This narrow margin explains why similar processing times yield different cell counts. On the L4, LeanRAN finishes one cell in about half a slot, while every dense baseline misses the deadline. At 512 antennas and 400\,MHz, no dense baseline meets the deadline for even one cell on any GPU. LeanRAN serves two cells on each A100 and one on the L4.

\subsection{AI Services on the Same GPU}
\label{sec:ai}

Shorter radio updates leave more time for inference, and smaller channel records leave more memory for requests. To measure this benefit, we run radio processing and a language model as separate processes that share one GPU through its default time slicing. Radio processing starts first, and the model uses the remaining memory. We serve 256-antenna cells with 128 users each and update their beamforming weights every 20\,ms, an interval at which 5G users can report their channels \citep{ts38214}. The language model, Qwen2.5 \citep{qwen2025}, runs in vLLM \citep{kwon2023vllm}. For every bar in Figure~\ref{fig:ai}, it answers the same batch of 512 requests, each with 256 input and 256 output tokens.

For a fair throughput comparison, both methods must meet every radio deadline, which means finishing each update within 20\,ms. In Figure~\ref{fig:ai}, these are the pairs with two solid bars. With 32 cells in panel (b), each radio update takes 3.2\,ms with LeanRAN and 6.8\,ms with the dense baseline when measured alone. The time saved goes to the language model, which delivers 45\% more tokens per second while using 30\% less GPU energy per token. At higher loads, the dense baseline begins missing deadlines. On all three GPUs, LeanRAN doubles the largest tested cell count that meets this deadline.

\section{Conclusion and Future Work}

Each new generation of cellular networks has added antennas and bandwidth to raise capacity, and the computation and energy needed to process the resulting channels have grown with them. LeanRAN demonstrates a way out of this bottleneck. By working directly with the few paths that create each channel, it produces the same results as dense CSI processing with substantially less memory and energy, and this advantage widens as networks scale.

We see this work as a foundation for rethinking how base stations process wireless channels. Paths often evolve more gradually than the channels they create, so base stations could track and predict them to anticipate how each channel will change. We plan to integrate channel estimation and path tracking into a GPU-accelerated radio stack such as NVIDIA Aerial \citep{aerial} and test it over the air.

This direction could remove a major obstacle to scaling future networks. Base stations could adopt much larger antenna arrays and wider bandwidths within practical computing and energy budgets, and the resources saved could bring many more AI services to the network edge.

\bibliography{refs}

@misc{aerial,
  author = {{NVIDIA}},
  title = {Aerial {CUDA}-Accelerated {RAN}},
  howpublished = {\url{https://github.com/NVIDIA/aerial-cuda-accelerated-ran}},
  year = {2026},
  note = {Accessed December 2026}
}

@misc{aerial26,
  author = {{NVIDIA}},
  title = {Aerial {CUDA}-Accelerated {RAN}, Release 26-1: Release Notes},
  howpublished = {\url{https://docs.nvidia.com/aerial/cuda-accelerated-ran/26-1/index.html}},
  year = {2026},
  note = {Accessed December 2026}
}

@misc{yao2026beaver,
  author = {Yuncheng Yao and Zhenzhou Qi and Junyao Zheng and Chung-Hsuan Tung and Danyang Zhuo and Tingjun Chen},
  title = {Beaver: Elastic {GPU} Sharing between {ML} and Latency-Critical {vRAN} Workloads},
  howpublished = {arXiv:2610.02522},
  year = {2026}
}

@misc{hamard2026scaleran,
  author = {Arthur Hamard and J{\'e}r{\'e}mie Leguay and Gopalasingham Aravinthan and Alberto Conte and Julien Lallet and Abdelkader Outtagarts},
  title = {{ScaleRAN}: A Runtime for Elastic {GPU} Resource Management in {AI-RAN}},
  howpublished = {arXiv:2610.23072},
  year = {2026}
}

@misc{xue2026weaver,
  author = {Leyang Xue and Tianxin Wang and Xin Zhe Khooi and Jiaxun Yang and Dheeraj Mahendiran and Yufeng Xia and Mun Choon Chan and Myungjin Lee and Mahesh K. Marina},
  title = {{WEAVER}: A System for {AI-RAN} Compute Sharing with Foundation Model Training},
  howpublished = {arXiv:2609.35276},
  year = {2026}
}

@misc{ts38214,
  author = {{3GPP}},
  title = {{NR}; Physical Layer Procedures for Data},
  howpublished = {Technical Specification TS 38.214},
  year = {2025}
}

@article{wen2018csinet,
  author = {Chao-Kai Wen and Wan-Ting Shih and Shi Jin},
  title = {Deep Learning for Massive {MIMO} {CSI} Feedback},
  journal = {IEEE Wireless Communications Letters},
  volume = {7},
  number = {5},
  pages = {748--751},
  year = {2018}
}

@inproceedings{murshed2027gcno,
  author = {Rafid Umayer Murshed and Shahab Hamidi-Rad and Akshay Malhotra and Elahe Soltanaghai},
  title = {{GCNO}: Gramian {C}hebyshev Neural Operator for Physics-Based Compression of Wireless Channels},
  booktitle = {Proceedings of the AAAI Conference on Artificial Intelligence},
  year = {2027},
  note = {To appear; arXiv:2608.18522}
}

@inproceedings{tillet2019triton,
  author = {Philippe Tillet and H. T. Kung and David Cox},
  title = {Triton: An Intermediate Language and Compiler for Tiled Neural Network Computations},
  booktitle = {Proceedings of the 3rd ACM SIGPLAN International Workshop on Machine Learning and Programming Languages},
  pages = {10--19},
  year = {2019}
}

@article{peel2005vector,
  author = {Christian B. Peel and Bertrand M. Hochwald and A. Lee Swindlehurst},
  title = {A Vector-Perturbation Technique for Near-Capacity Multiantenna Multiuser Communication, Part {I}: Channel Inversion and Regularization},
  journal = {IEEE Transactions on Communications},
  volume = {53},
  number = {1},
  pages = {195--202},
  year = {2005}
}

@misc{hoydis2023sionnart,
  author = {Jakob Hoydis and Fay{\c{c}}al {A\"{i}t Aoudia} and Sebastian Cammerer and Merlin Nimier-David and Nikolaus Binder and Guillermo Marcus and Alexander Keller},
  title = {Sionna {RT}: Differentiable Ray Tracing for Radio Propagation Modeling},
  howpublished = {arXiv:2303.11103},
  year = {2023}
}

@misc{qwen2025,
  author = {{Qwen Team}},
  title = {{Qwen2.5} Technical Report},
  howpublished = {arXiv:2412.15115},
  year = {2025}
}

@inproceedings{kwon2023vllm,
  author = {Woosuk Kwon and Zhuohan Li and Siyuan Zhuang and Ying Sheng and Lianmin Zheng and Cody Hao Yu and Joseph E. Gonzalez and Hao Zhang and Ion Stoica},
  title = {Efficient Memory Management for Large Language Model Serving with {PagedAttention}},
  booktitle = {Proceedings of the 29th Symposium on Operating Systems Principles},
  pages = {611--626},
  year = {2023}
}

@inproceedings{ding2020agora,
  author = {Jian Ding and Rahman Doost-Mohammady and Anuj Kalia and Lin Zhong},
  title = {Agora: Real-time Massive {MIMO} Baseband Processing in Software},
  booktitle = {Proceedings of the 16th International Conference on Emerging Networking EXperiments and Technologies (CoNEXT)},
  year = {2020},
  doi = {10.1145/3386367.3431296}
}

@inproceedings{gong2023hydra,
  author = {Junzhi Gong and Anuj Kalia and Minlan Yu},
  title = {Scalable Distributed Massive {MIMO} Baseband Processing},
  booktitle = {Proceedings of the 20th USENIX Symposium on Networked Systems Design and Implementation (NSDI)},
  year = {2023}
}

@article{yoo2006optimality,
  author = {Taesang Yoo and Andrea Goldsmith},
  title = {On the Optimality of Multiantenna Broadcast Scheduling Using Zero-Forcing Beamforming},
  journal = {IEEE Journal on Selected Areas in Communications},
  volume = {24},
  number = {3},
  pages = {528--541},
  year = {2006},
  doi = {10.1109/JSAC.2005.862421}
}

@techreport{holma2023extreme,
  author = {Harri Holma and Harish Viswanathan and Preben Mogensen},
  title = {Extreme Massive {MIMO} for Macro Cell Capacity Boost in {5G-Advanced} and {6G}},
  institution = {Nokia},
  type = {White Paper},
  year = {2023}
}

@misc{lee2026xmimo,
  author = {Seunghyun Lee and Jungmin Yoon and Sangwon Jung and Young-Han Nam and Gary Xu and Chan-Byoung Chae and Juho Lee and Jianzhong Zhang},
  title = {Extreme-{MIMO} Field Trials in 7 {GHz} Band: Unlocking the Potential of New Spectrum for {6G}},
  howpublished = {arXiv:2603.21632},
  year = {2026}
}

\end{document}